\documentclass[11pt,journal,onecolumn]{IEEEtran}

\usepackage{cite}
\usepackage{amsmath,amssymb,amsfonts}
\usepackage{amsthm}
\usepackage{graphicx}
\usepackage{booktabs}
\usepackage{url}
\usepackage{tikz}
\usetikzlibrary{arrows.meta, positioning, calc}

\newtheorem{theorem}{Theorem}

\newcommand{\Kphy}{K_{\text{phy}}}
\newcommand{\Kpqc}{K_{\text{pqc}}}
\newcommand{\Ks}{K_{\text{s}}}

\begin{document}

\title{Hybrid Physical-Layer and ML-KEM-768 Key Establishment for 5G~NR: Composing Entropy-Bounded Channel Keys with a Post-Quantum KEM over RRC}

\author{Sachinkumar~B.~Mallikarjun\IEEEauthorrefmark{1} and Hans~D.~Schotten\IEEEauthorrefmark{1}\IEEEauthorrefmark{2}\\[1.5ex]
{\normalsize\normalfont
\IEEEauthorrefmark{1}Division of Wireless Communications and Radio Navigation,\\
Department of Electrical and Computer Engineering,\\
RPTU University Kaiserslautern-Landau, Kaiserslautern, Germany\\[0.5ex]
\IEEEauthorrefmark{2}German Research Center for Artificial Intelligence (DFKI), Kaiserslautern, Germany\\[0.5ex]
E-mail: \{mallikar, schotten\}@rptu.de, schotten@dfki.de}%
\thanks{This work was supported by the German Federal Ministry of Research, Technology, and Space (BMFTR) under the projects ``Open6GHub+'' (16KIS2406) and ``SUSTAINET\_guarDian'' (16KIS2239K). The authors alone are responsible for the content.}%
}

\maketitle

\begin{abstract}
Physical-layer secret key generation (SKG) from 5G~NR SRS and CSI-RS gives keys whose secrecy does not rest on a computational assumption, but only when the channel supplies enough entropy and the eavesdropper's channel is decorrelated from the legitimate one. A post-quantum key encapsulation mechanism (KEM) such as ML-KEM-768 gives computational security against quantum adversaries without either condition. This paper composes the two over the in-stack SKG protocol of our companion work, in which a schedule message and three RRC messages carry reconciliation and key verification. The physical-layer key enters an HKDF combiner with its entropy-bounded length, which may be zero, and the UE returns hashes for both the hybrid key and the KEM-only key, so that the gNB selects the strongest key that both sides hold without an additional round trip. We state the composition as a theorem with a minimum over a physical-layer path and a KEM path under a dual-PRF assumption on HMAC, and show that a recovered KEM secret leaves an $m$-bit physical-layer key with about $m/2$ bits of security against Grover search. Applied to 173 recorded in-stack session outcomes, the rule yields a session key on every session: the 40 over-the-air sessions and 43 refused emulator sessions fall back to the KEM alone, and 90 sessions carry a physical-layer contribution of 46 to 462 bits, of which 73 reach 256 bits. At the security margin used by the stack, a single 72\,s cycle can therefore give 128-bit post-quantum security from the channel alone, but not at a statistical distance of $2^{-128}$, which motivates the hybrid. ML-KEM adds 2{,}336 bytes to the session signalling and about 0.26\,ms of computation with a compiled implementation, and two independent FIPS~203 implementations interoperate on all 400 cross-tests.
\end{abstract}


\section{Introduction}
\label{sec:intro}

\IEEEPARstart{A}{n} adversary that records key-establishment traffic today and obtains a cryptographically relevant quantum computer later can recover keys agreed with elliptic-curve Diffie--Hellman, since Shor's algorithm solves the underlying discrete-logarithm problem~\cite{shor1997, mosca2018}. Two responses exist for wireless links. The first is a post-quantum KEM. ML-KEM, standardised in FIPS~203~\cite{nistFIPS203}, rests on the module learning-with-errors problem and is being deployed in hybrid form alongside classical key exchange~\cite{ietfTLSHybrid2024}. The second is physical-layer secret key generation (SKG), in which two nodes distil a key from the randomness of their reciprocal channel and remove what an eavesdropper may know by privacy amplification~\cite{maurer1993, ahlswede1993, bennett1995}. Its secrecy does not depend on a computational assumption.

The two have complementary failure modes. ML-KEM fails if its hardness assumption fails or if an implementation leaks. SKG fails if the channel carries too little entropy or if the eavesdropper's channel is correlated with the legitimate one~\cite{jana2009, zhang2020frontier}. Our in-stack work on 5G~NR showed that the first SKG failure is not hypothetical. In an OpenAirInterface (OAI) gNB and UE over the air, sessions that reconciled to identical bits carried almost no entropy, and an independent-bit length rule reported kilobit keys from about one bit~\cite{arxivCompanion}. With an entropy-bounded length, the same stack refuses such sessions and produces keys only where the channel supports them, on a hardware channel emulator~\cite{arxivCompanion}. The physical-layer key is then sometimes long, sometimes short, and sometimes absent.

This paper asks how a post-quantum KEM should be composed with such a key. A combiner that treats the physical-layer key as always present either aborts the session whenever SKG refuses or silently hides a weak physical-layer key behind the KEM. We instead make the physical-layer contribution explicit and variable, carry it in the existing messages, and quantify what it adds. The contributions are as follows.

\begin{itemize}
\item \emph{A composition rule with a variable physical-layer input} (Section~\ref{sec:design}). The entropy-bounded key $\Kphy$ of $m \ge 0$ bits enters an HKDF combiner~\cite{rfc5869, krawczyk2010hmac} together with the ML-KEM-768 shared secret, bound to the ciphertext and the radio configuration. The UE returns hashes for the hybrid key and for the KEM-only key, and the gNB selects the strongest key that both sides hold. A session key is established whenever the KEM succeeds, and the gNB records whether it carries a physical-layer contribution.
\item \emph{Integration into the in-stack RRC protocol} (Section~\ref{sec:protocol}). The ML-KEM public key travels in the reconciliation request M1 and the ciphertext in the key-verification message M2 of the protocol in~\cite{ws13companion}, so no message or round trip is added. The increase is 2{,}336 bytes per session.
\item \emph{A security statement in minimum form} (Section~\ref{sec:security}). Under a dual-PRF assumption on HMAC~\cite{bindel2019hybrid, bellare2015dual}, the session key is secure if either the physical-layer path or the KEM path is, and the physical-layer path of an $m$-bit key gives about $m/2$ bits against Grover search~\cite{grover1996}.
\item \emph{A composition analysis on recorded in-stack outcomes} (Section~\ref{sec:composition}). Applied to 173 session outcomes from the over-the-air and emulator campaigns of~\cite{arxivCompanion}, the rule yields a session key on all of them and a physical-layer contribution on 90. We give the share of sessions whose channel key alone reaches 128-bit post-quantum security, and show how this changes with the statistical security margin.
\item \emph{Implementation measurements} (Section~\ref{sec:measurements}). Benchmarks of a compiled and a pure-Python ML-KEM-768 implementation, interoperability between the two on 400 cross-tests, implicit rejection under ciphertext tampering, and the statistical behaviour of the combiner.
\end{itemize}

The scope is stated here and in Section~\ref{sec:limits}. ML-KEM has not yet been executed inside the OAI RRC path. The composition analysis applies the protocol to the recorded outcome of each in-stack session, with the physical-layer key replaced by a random string of the recorded length, because the keys themselves were not logged. The analysis therefore validates the selection logic, the message sizes and the security accounting, not an end-to-end hybrid run.

\section{Related Work}
\label{sec:related}

\emph{SKG on 5G~NR.} Wang~\textit{et~al.}~\cite{wang2025realtime} and Guo~\textit{et~al.}~\cite{guo2025highentropy} integrate DM-RS-based key generation into OAI. Bagheri~\textit{et~al.}~\cite{bagheri2024phyveg} evaluate SRS reciprocity on OAI, and Li~\textit{et~al.}~\cite{li2025beamspace} and Ye~\textit{et~al.}~\cite{ye2025dmrs} propose LDPC reconciliation for NR. Our earlier work demonstrated bilateral SRS/CSI-RS SKG offline~\cite{mallikarjunWiMob2026}, defined its in-stack protocol~\cite{ws13companion}, and bounded the key length by an entropy estimate inside the live stack~\cite{arxivCompanion}. None of these works considers a quantum adversary.

\emph{Hybrid key establishment.} Hybrid designs combine a classical and a post-quantum shared secret so that the result stays secure if either does. Giacon~\textit{et~al.}~\cite{giacon2018kem} and Bindel~\textit{et~al.}~\cite{bindel2019hybrid} formalised KEM combiners, the latter relying on a dual-PRF property of the key derivation function, for which Bellare and Lysyanskaya give a validation of HMAC~\cite{bellare2015dual}. The IETF design for TLS~1.3 concatenates the two secrets as input to the HKDF key schedule~\cite{ietfTLSHybrid2024}.

\emph{Channels and post-quantum KEMs.} Gonz\'{a}lez de la Torre~\textit{et~al.}~\cite{gonzalez2025wkyber} replace the error sampling of Kyber by channel noise to reduce the cost on constrained devices. Their scheme uses the channel as a noise source inside the KEM, not as a source of shared randomness, and it is evaluated in simulation. In the work reviewed above we did not find a composition of channel-reciprocity keys with a standardised post-quantum KEM over cellular signalling, nor an analysis of how such a composition should treat a physical-layer key whose length varies and may be zero.

\section{System and Threat Model}
\label{sec:system}

\subsection{In-Stack SKG}
\label{sec:instack}

The physical-layer key comes from the in-stack procedure of~\cite{ws13companion, arxivCompanion}, which we summarise. The gNB and UE run OAI 5G~NR on USRP~B210 radios in band n78 at 3.75\,GHz with 40\,MHz bandwidth. The gNB estimates the uplink channel from the SRS and the UE the downlink channel from the CSI-RS. Before probing, the gNB announces the probe schedule in a 24-byte message M0, and both nodes pair probes implicitly by system frame number and slot. Each node averages 372 subcarriers into 12 subbands, denoises and normalises each probe locally, and keeps one bit per subband only where its value is far from the per-probe median, on every third probe. A cycle accumulates 900 probes at 80\,ms, i.e.\ 72\,s. The gNB sends the kept-position mask and an LDPC syndrome in M1, the UE reconciles, both apply Toeplitz privacy amplification, and the UE returns the SHA-256 hash of its key, the leakage and the key length in M2. The gNB answers in M3.

The key length is set by an entropy estimate $H_{\mathcal{K}}$ of the kept bits, computed identically on both nodes:
\begin{equation}
m = \max\bigl(0,\; \lfloor H_{\mathcal{K}} - S_{\text{leaked}} - \epsilon \rfloor\bigr),
\label{eq:m}
\end{equation}
with $S_{\text{leaked}}$ the reconciliation leakage and $\epsilon = 32$\,bits the margin used in all recorded sessions. A session with $m = 0$ is refused. Over the air on a near-line-of-sight laboratory link every session was refused, and through the emulator the stack issued keys on reciprocal, frequency-selective fading channels and refused frozen and constant-magnitude ones~\cite{arxivCompanion}. $H_{\mathcal{K}}$ is a model of the entropy, not a measurement of min-entropy, and the companion study treats it as such~\cite{arxivCompanion}.

\subsection{Threat Model}
\label{sec:threat}

The adversary Eve records every over-the-air transmission and every RRC message of the session: M0 to M3, including the mask, the syndrome, the hashes, the ML-KEM public key and the ciphertext. She may later obtain a quantum computer. She observes the SRS and CSI-RS through her own channel. Active manipulation of RRC messages is prevented by RRC integrity protection after access-stratum security is established~\cite{3gpp33501}; we consider a passive adversary for secrecy and treat tampering as a failure to be detected. We consider two compromise events. In the first, Eve's channel is correlated enough with the legitimate one, or the channel carries too little entropy, that $\Kphy$ is not secret. In the second, ML-KEM-768 is broken or its implementation leaks $\Kpqc$. The design goal is a session key that remains secure if either event fails to occur.

\section{Hybrid Key Derivation}
\label{sec:design}

\subsection{Combiner}

Let $\Kphy$ be the gNB's physical-layer key of $m$ bits, with $\Kphy = \varnothing$ when $m = 0$, and let $(\text{ct}, \Kpqc)$ be the ML-KEM-768 ciphertext and 32-byte shared secret. The session key is
\begin{align}
\text{PRK}_1 &= \text{HMAC}(\Kphy,\; \Kpqc), \label{eq:prk1}\\
\text{PRK}_2 &= \text{HMAC}\bigl(\text{PRK}_1,\; \text{SHA256}(\text{ct}) \,\Vert\, \text{cfg} \,\Vert\, \text{v}\bigr), \label{eq:prk2}\\
\Ks &= \text{HKDF-Expand}(\text{PRK}_2,\; \texttt{"skg-hybrid"},\; 32), \label{eq:ks}
\end{align}
with HMAC-SHA256 throughout. Step~\eqref{eq:prk1} is HKDF-Extract with $\Kphy$ as salt; for $\Kphy = \varnothing$, HMAC uses the all-zero key, as RFC~5869 specifies for an absent salt~\cite{rfc5869}. Step~\eqref{eq:prk2} binds the key to this session's ciphertext and to a 16-byte serialisation cfg of the SRS and CSI-RS configuration, together with a protocol version v. Both nodes hold cfg, so it is not transmitted; a mismatch produces different keys and is caught by the hash comparison.

\subsection{Selection Without an Extra Round Trip}
\label{sec:selection}

The UE computes two candidate keys: $\Ks^{\text{hyb}}$ with its own $\Kphy$, and $\Ks^{\text{kem}}$ with $\Kphy = \varnothing$. M2 carries the existing hash of the physical-layer key and two further hashes,
\begin{equation}
h_{\text{phy}} = \text{H}(\texttt{"phy"} \Vert \Kphy), \quad h_{\text{x}} = \text{H}(\texttt{"ses"} \Vert \Ks^{\text{x}}),
\end{equation}
for $\text{x} \in \{\text{hyb}, \text{kem}\}$, with H the SHA-256 function. The gNB decapsulates and selects as follows. If $m > 0$ and $h_{\text{phy}}$ matches its own key, it derives $\Ks^{\text{hyb}}$ and checks $h_{\text{hyb}}$. Otherwise it derives $\Ks^{\text{kem}}$ and checks $h_{\text{kem}}$. M3 returns one of \emph{hybrid}, \emph{kemOnly} or \emph{reject}, and both nodes install the indicated key. The gNB thus learns, per session, whether the key carries a physical-layer contribution and of how many bits, which a policy can use, for example to require a physical-layer contribution for some services.

The selection has three outcomes. When SKG produces a verified key, the session key is hybrid. When SKG refuses ($m = 0$) or reconciliation leaves a residual mismatch, the session key rests on ML-KEM alone, and the session is not lost. When the ciphertext is altered, decapsulation returns an unrelated value by implicit rejection~\cite{nistFIPS203}, both hashes fail, and the gNB rejects.

\subsection{Correctness}

Both nodes derive the same $\Ks^{\text{hyb}}$ if and only if their physical-layer keys agree and ML-KEM decapsulation succeeds, whose failure probability is below $2^{-164}$ for ML-KEM-768~\cite{nistFIPS203}. Both derive the same $\Ks^{\text{kem}}$ if and only if decapsulation succeeds. HKDF is deterministic, so no further condition arises. The KEM therefore cannot mask a broken physical-layer key, because the selection uses $h_{\text{phy}}$ to decide whether the hybrid key is valid, and it cannot be masked by one, because $h_{\text{kem}}$ is checked separately.

\section{Protocol Integration}
\label{sec:protocol}

\subsection{Messages}

\begin{figure}[t]
\centering
\begin{tikzpicture}[
  font=\footnotesize,
  msg/.style={-{Stealth[length=4pt]}, thick},
  lbl/.style={fill=white, inner sep=1pt, align=center}]
  \def\xA{0}
  \def\xB{6.6}
  \node[draw, minimum width=1.6cm, minimum height=0.5cm] at (\xA, 0) {gNB (Alice)};
  \node[draw, minimum width=1.6cm, minimum height=0.5cm] at (\xB, 0) {UE (Bob)};
  \draw[dashed] (\xA, -0.25) -- (\xA, -7.0);
  \draw[dashed] (\xB, -0.25) -- (\xB, -7.0);
  \draw[msg] (\xA, -0.8) -- node[lbl, above] {M0 schedule} node[lbl, below] {24\,B} (\xB, -0.8);
  \node[lbl] at (3.3, -1.75) {SRS / CSI-RS probes, 72\,s; local processing\\ gNB: $(\text{pk}, \text{sk}) \leftarrow \text{KeyGen}()$ during accumulation};
  \draw[msg] (\xA, -2.9) -- node[lbl, above] {M1 mask, syndrome, \textbf{pk}} node[lbl, below] {1{,}050--1{,}073\,B $+$ \textbf{1{,}184\,B}} (\xB, -2.9);
  \node[lbl] at (3.3, -3.85) {UE: reconcile, $\Kphy$; $(\text{ct}, \Kpqc) \leftarrow \text{Encaps}(\text{pk})$;\\ $\Ks^{\text{hyb}}$, $\Ks^{\text{kem}}$};
  \draw[msg] (\xB, -4.9) -- node[lbl, above] {M2 $h_{\text{phy}}$, $S_{\text{leaked}}$, $m$, \textbf{ct}, \textbf{$h_{\text{hyb}}$}, \textbf{$h_{\text{kem}}$}} node[lbl, below] {40\,B $+$ \textbf{1{,}152\,B}} (\xA, -4.9);
  \node[lbl] at (3.3, -5.75) {gNB: Decaps; select hybrid or kemOnly};
  \draw[msg] (\xA, -6.5) -- node[lbl, above] {M3 hybrid / kemOnly / reject} node[lbl, below] {1\,B} (\xB, -6.5);
\end{tikzpicture}
\caption{Hybrid session over the in-stack SKG protocol of~\cite{ws13companion}. Bold fields are added by the hybrid. The ML-KEM key pair is generated during the 72\,s accumulation, off the critical path.}
\label{fig:msc}
\end{figure}
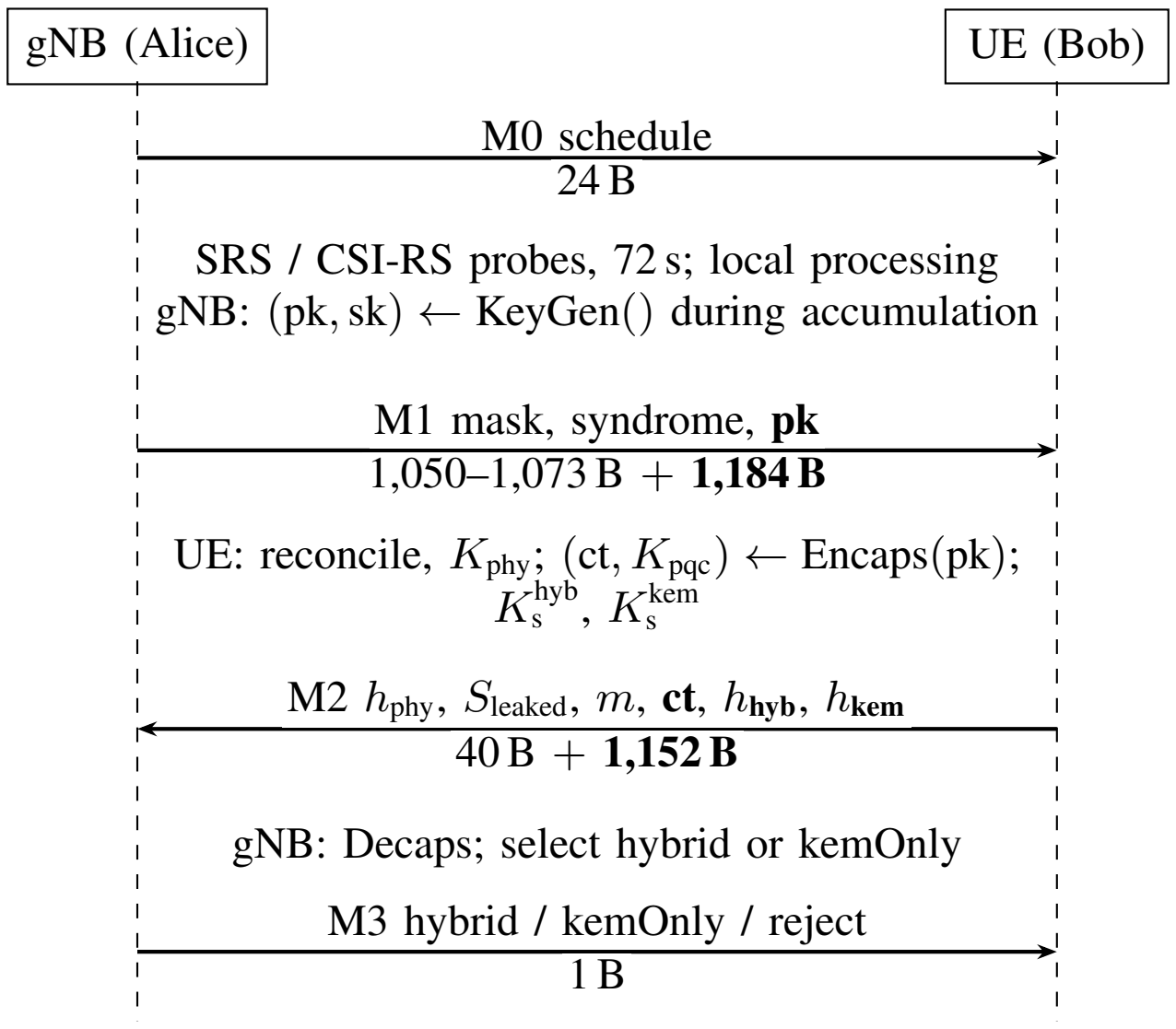

The hybrid adds fields to the existing messages of~\cite{ws13companion}; it adds no message. Fig.~\ref{fig:msc} shows the exchange.

The information elements extend those of~\cite{ws13companion} as follows:
{\scriptsize
\begin{verbatim}
SKG-ReconciliationRequest ::= SEQUENCE {
  ...                                  -- as in [ws13]
  mlkem-public-key OCTET STRING (SIZE(1184)) OPTIONAL }
SKG-KeyVerification ::= SEQUENCE {
  key-hash         BIT STRING (SIZE(256)),  -- h_phy
  leaked           INTEGER (0..16777215),
  key-length       INTEGER (0..16777215),   -- m, 0 = none
  mlkem-ciphertext OCTET STRING (SIZE(1088)) OPTIONAL,
  hybrid-hash      BIT STRING (SIZE(256)) OPTIONAL,
  kem-only-hash    BIT STRING (SIZE(256)) OPTIONAL }
SKG-KeyConfirmation ::= SEQUENCE {
  status ENUMERATED {hybrid, kemOnly, reject} }
\end{verbatim}
}

The public key is ephemeral: a fresh key pair is generated for each cycle and the secret key is erased after decapsulation. Because the key pair does not depend on the channel, the gNB generates it during accumulation, and only encapsulation, decapsulation and the combiner lie on the critical path after the last probe.

\subsection{Signalling Size}

Table~\ref{tab:signalling} gives the message sizes. The reconciliation parts are measured values from the in-stack sessions~\cite{ws13companion, arxivCompanion}; the ML-KEM fields have the sizes fixed by FIPS~203. The hybrid adds 2{,}336 bytes per session, independent of the channel. M1 grows to at most 2{,}257 bytes and M2 to 1{,}192 bytes. Both are well below the maximum PDCP SDU size of 9{,}000 bytes~\cite{3gpp38323}, so neither requires RRC segmentation. At a downlink rate of 1\,Mbit/s the public key adds about 9.5\,ms to M1, and at an uplink rate of 1\,Mbit/s the ciphertext and hashes add about 9.2\,ms to M2. Against a 72\,s probing cycle both are negligible.

\begin{table}[t]
\centering
\caption{Signalling per Session (Bytes)}
\label{tab:signalling}
\footnotesize
\setlength{\tabcolsep}{4pt}
\begin{tabular}{lrrr}
\toprule
\textbf{Message} & \textbf{No mask} & \textbf{Guard band} & \textbf{Hybrid, guard band} \\
\midrule
M0 & 24 & 24 & 24 \\
M1 & 387 & 1{,}050--1{,}073 & 2{,}234--2{,}257 \\
M2 & 40 & 40 & 1{,}192 \\
M3 & 1 & 1 & 1 \\
\midrule
\textbf{Total} & \textbf{452} & \textbf{1{,}115--1{,}138} & \textbf{3{,}451--3{,}474} \\
\bottomrule
\end{tabular}
\\[1mm]
\parbox{\columnwidth}{\footnotesize No mask: LDPC session without the guard band~\cite{ws13companion}. Guard band: LDPC sessions with the kept-position mask~\cite{arxivCompanion}. Hybrid: adds the public key (1{,}184\,B) to M1 and the ciphertext (1{,}088\,B) and two hashes (64\,B) to M2.}
\end{table}

\section{Security}
\label{sec:security}

\subsection{Composition}

Let $E$ denote everything Eve holds about $\Kphy$ before ML-KEM is considered: her own channel observations and the transcript M0 to M3 apart from the ML-KEM fields. Let $\varepsilon_{\text{phy}}$ be the statistical distance of $\Kphy$ from a uniform $m$-bit string given $E$. If $H_{\mathcal{K}}$ lower-bounds the smooth min-entropy of the gNB's kept bits given $E$, the leftover hash lemma gives $\varepsilon_{\text{phy}} \le 2^{-\epsilon/2 - 1}$ for the length~\eqref{eq:m}, also against quantum side information~\cite{ill1989, tomamichel2011leftoverhash}.

\begin{theorem}
\label{thm:hybrid}
Model HMAC-SHA256 as a PRF when keyed through its key input and as a PRF when keyed through its message input (dual PRF). For any adversary $\mathcal{A}$ that distinguishes $\Ks$ from a uniform 256-bit string given $E$ and the full transcript,
\begin{multline}
\text{Adv}(\mathcal{A}) \le \min\Bigl\{ \varepsilon_{\text{phy}} + \text{Adv}^{\text{prf}}_{\text{key}}(\mathcal{B}_1; m),\;\; \text{Adv}^{\text{ind-cca}}_{\text{ML-KEM}}(\mathcal{B}_2) \\ + \text{Adv}^{\text{prf}}_{\text{msg}}(\mathcal{B}_3) \Bigr\} + 2\,\text{Adv}^{\text{prf}}_{\text{key}}(\mathcal{B}_4; 256),
\label{eq:thm}
\end{multline}
where $\text{Adv}^{\text{prf}}_{\text{key}}(\cdot; m)$ is the PRF advantage of HMAC with an $m$-bit key, and the first term in the minimum is 1 when $m = 0$.
\end{theorem}

\begin{proof}[Proof sketch]
Two sequences of games lead to a uniform $\text{PRK}_1$. On the physical-layer path, replace $\Kphy$ by a uniform $m$-bit string, at a cost of $\varepsilon_{\text{phy}}$; $\text{PRK}_1$ is then the output of HMAC under a uniform secret key, and replacing it by a uniform string costs the PRF advantage in the key input. On the KEM path, replace $\Kpqc$ by a uniform string, at a cost of the IND-CCA advantage against ML-KEM-768 (ephemeral keys require only IND-CPA, which IND-CCA implies); $\text{PRK}_1$ is then HMAC with a uniform message input, and the dual-PRF assumption replaces it by a uniform string. The adversary's advantage is bounded by whichever path is shorter. From a uniform $\text{PRK}_1$, steps~\eqref{eq:prk2} and~\eqref{eq:ks} are PRF evaluations under uniform 256-bit keys, which gives the last term. The construction follows the dual-PRF combiners of~\cite{bindel2019hybrid}; the dual-PRF property of HMAC is the assumption validated in~\cite{bellare2015dual}.
\end{proof}

\subsection{Post-Quantum Strength of the Physical-Layer Path}

If ML-KEM is broken, $\Ks^{\text{hyb}}$ is a public function of $\Kphy$, and $h_{\text{phy}}$ in M2 lets Eve test candidates. Recovering an $m$-bit key that is close to uniform then takes about $2^m$ classical or about $2^{m/2}$ quantum evaluations by Grover search~\cite{grover1996}. We therefore take
\begin{equation}
b_{\text{PQ}} = \min(m/2,\; 128)
\label{eq:bpq}
\end{equation}
as the post-quantum security of the physical-layer path, in bits, valid when $\varepsilon_{\text{phy}}$ is negligible. A physical-layer contribution therefore reaches 128-bit post-quantum security only for $m \ge 256$.

The second condition matters. At the margin $\epsilon = 32$ used by the stack, the bound above gives $\varepsilon_{\text{phy}} \le 2^{-17}$, which is a statistical guarantee far weaker than 128 bits. Reaching $\varepsilon_{\text{phy}} \le 2^{-128}$ requires $\epsilon = 254$, which shortens every key by 222 bits relative to~\eqref{eq:m}. Section~\ref{sec:composition} evaluates both settings.

\subsection{What the Transcript Reveals}

The public key and ciphertext reveal nothing about $\Kpqc$ beyond the IND-CCA advantage. The hashes $h_{\text{phy}}$, $h_{\text{hyb}}$ and $h_{\text{kem}}$ are domain-separated and reveal nothing beyond what the search argument above already accounts for. The status in M3 and the key length $m$ in M2 are public: Eve learns whether a session carries a physical-layer contribution and how long it is, which the security statement above does not need to hide. Replay of an earlier M1 meets a fresh key pair and a different channel realisation and fails at the hash comparison. RRC integrity protection prevents substitution of the public key or ciphertext by an active attacker~\cite{3gpp33501}.

\section{Composition on Recorded In-Stack Sessions}
\label{sec:composition}

\subsection{Method}

We applied the protocol of Sections~\ref{sec:design} and~\ref{sec:protocol} to every valid session outcome recorded in the in-stack campaigns of~\cite{arxivCompanion}: 40 over-the-air sessions with the median quantiser, 91 single-UE emulator sessions, and 42 keys from 21 two-UE emulator runs. For each outcome we ran a two-party exchange in which the gNB used a compiled ML-KEM-768 implementation and the UE a pure-Python one (Section~\ref{sec:measurements}). The physical-layer key was a random string of the recorded length $m$, identical on both sides, because every recorded key had matched its hash and the keys themselves were not logged. Refused sessions used $\Kphy = \varnothing$. In addition, 30 sessions with a one-bit mismatch between the two physical-layer keys and 20 sessions with a tampered ciphertext were injected.

\subsection{Session Keys and Physical-Layer Contribution}

Table~\ref{tab:composition} lists the outcomes. Every recorded session produced a matching session key. The 40 over-the-air sessions and the 43 refused emulator sessions, which include the median-quantiser sessions, the frozen-channel and constant-magnitude controls, and the scenarios outside the operating envelope, fell back to ML-KEM alone. The remaining 90 sessions carried a physical-layer contribution. All 30 injected mismatches fell back to ML-KEM alone, as the selection rule requires, and all 20 tampered ciphertexts were rejected.

\begin{table}[t]
\centering
\caption{Composition on Recorded In-Stack Session Outcomes}
\label{tab:composition}
\footnotesize
\setlength{\tabcolsep}{3pt}
\begin{tabular}{lrrrrr}
\toprule
\textbf{Data set} & \textbf{Sess.} & \textbf{Hybrid} & \textbf{KEM only} & \textbf{$m$ (bits)} & \textbf{Agree} \\
\midrule
Over the air & 40 & 0 & 40 & -- & 40 \\
Emulator, one UE & 91 & 48 & 43 & 46--429 & 91 \\
Emulator, two UEs & 42 & 42 & 0 & 259--462 & 42 \\
\midrule
Injected mismatch & 30 & 0 & 30 & -- & 30 \\
Tampered ciphertext & 20 & 0 & 0 & -- & 0$^{a}$ \\
\bottomrule
\end{tabular}
\\[1mm]
\parbox{\columnwidth}{\footnotesize $m$: range of the recorded physical-layer key lengths. Agree: sessions in which both nodes installed the same key. $^{a}$All 20 rejected in M3.}
\end{table}

The composition changes availability as well as security. Without the KEM, an in-stack SKG session either yields a key or ends without one; on the over-the-air link of~\cite{arxivCompanion} none did. With the selection rule, every session ends with a key, and the gNB knows which of them rest on the channel.

\subsection{Post-Quantum Strength of the Channel Contribution}

Table~\ref{tab:pq} applies~\eqref{eq:bpq} to the recorded lengths. At the stack's margin, 31 of the 48 keyed single-UE sessions and all 42 two-UE keys have $m \ge 256$, so their physical-layer contribution alone would give 128-bit security against Grover search if ML-KEM were broken; the median single-UE key, 304.5 bits, does. With the margin raised so that $\varepsilon_{\text{phy}} \le 2^{-128}$, no session reaches 256 bits, and 13 single-UE and 23 two-UE sessions keep $m \ge 128$, i.e.\ 64-bit post-quantum security from the channel alone. Within one 72\,s cycle, the channel can therefore provide a post-quantum-strength key only at a weak statistical margin, and a strong statistical margin requires the KEM or several cycles. This is the quantitative case for the hybrid: the KEM provides the 128-bit level, and the channel adds an independent layer whose strength is known per session.

\begin{table}[t]
\centering
\caption{Physical-Layer Contribution and Post-Quantum Strength}
\label{tab:pq}
\footnotesize
\setlength{\tabcolsep}{3pt}
\begin{tabular}{lrrrr}
\toprule
& \multicolumn{2}{c}{$\epsilon = 32$, $\varepsilon_{\text{phy}} \le 2^{-17}$} & \multicolumn{2}{c}{$\epsilon = 254$, $\varepsilon_{\text{phy}} \le 2^{-128}$} \\
\cmidrule(lr){2-3} \cmidrule(lr){4-5}
\textbf{Keyed sessions} & $m \ge 128$ & $m \ge 256$ & $m \ge 128$ & $m \ge 256$ \\
\midrule
Over the air (0) & -- & -- & -- & -- \\
One UE (48) & 44 & 31 & 13 & 0 \\
Two UEs (42) & 42 & 42 & 23 & 0 \\
\bottomrule
\end{tabular}
\\[1mm]
\parbox{\columnwidth}{\footnotesize $m \ge 128$ and $m \ge 256$ correspond to 64- and 128-bit post-quantum security of the physical-layer path by~\eqref{eq:bpq}. The $\epsilon = 254$ columns subtract 222 bits from each recorded length. Lengths are those issued with the entropy estimate $H_{\mathcal{K}}$; a lower estimate shortens them and moves sessions toward the KEM-only case, which the composition handles without loss of a session.}
\end{table}

Accumulating the physical-layer keys of several cycles before the combiner raises $m$ at the cost of time. With the recorded single-UE median of 304.5 bits per cycle, about two cycles, i.e.\ 2.4 minutes, give $m \ge 256$ at $\varepsilon_{\text{phy}} \le 2^{-128}$ if the cycles are independent; the companion study notes that repeated runs on the emulator can share fading stretches~\cite{arxivCompanion}, so independence must be checked before keys are accumulated.

\section{Implementation Measurements}
\label{sec:measurements}

\subsection{ML-KEM-768 and Combiner Cost}

Table~\ref{tab:bench} gives the cost of the operations on an Intel Xeon processor at 2.1\,GHz in a virtual machine with Python~3.13. The compiled implementation is the \texttt{pqcrypto}~1.0.0 binding; the pure-Python one is \texttt{kyber-py}~1.2.0. Both implement FIPS~203. Values are medians over 2{,}000 and 30 calls and include the Python call overhead.

\begin{table}[t]
\centering
\caption{Cost per Operation (x86-64, Median)}
\label{tab:bench}
\footnotesize
\begin{tabular}{lrr}
\toprule
\textbf{Operation} & \textbf{Compiled ($\mu$s)} & \textbf{Pure Python (ms)} \\
\midrule
KeyGen (gNB, off critical path) & 67 & 2.87 \\
Encaps (UE) & 76 & 3.84 \\
Decaps (gNB) & 96 & 5.23 \\
Combiner, Eqs.~\eqref{eq:prk1}--\eqref{eq:ks} & 5.5 & -- \\
\midrule
\textbf{Per session} & \textbf{$\approx$255} & \textbf{$\approx$12} \\
\bottomrule
\end{tabular}
\\[1mm]
\parbox{\columnwidth}{\footnotesize 99th percentiles of the compiled implementation: 130, 146 and 185\,$\mu$s. The UE computes the combiner twice; per session includes this. Target-platform (ARM) costs were not measured.}
\end{table}

With the compiled implementation the hybrid adds about 0.26\,ms per session, of which KeyGen runs during the 72\,s accumulation. The operations run once per cycle, after the last probe, and do not touch the per-probe processing, whose estimated cost is below 2.5\,$\mu$s per probe~\cite{ws13companion}. The pure-Python implementation is about 50 times slower and offers no constant-time guarantee; it serves here as an independent second implementation, not as a deployment candidate.

\subsection{Interoperability and Combiner Checks}

In 200 exchanges with compiled key generation and decapsulation and pure-Python encapsulation, and 200 with the roles reversed, all shared secrets matched. A single flipped ciphertext bit changed the decapsulated secret in every trial, as implicit rejection requires. Over 2{,}000 single-bit flips of $\Kphy$ or $\Kpqc$, the combiner output changed in 50.05\% of its bits on average, with a range of 39.1 to 60.2\% per trial, consistent with a pseudorandom function. With $\Kphy = \varnothing$, the combiner is deterministic and its output differs from every hybrid output with the same $\Kpqc$.

\section{Discussion and Limitations}
\label{sec:limits}

\emph{No in-stack hybrid run.} ML-KEM has not been executed inside the OAI RRC path. The composition results apply the protocol to recorded session outcomes with stand-in physical-layer keys of the recorded lengths. They confirm the selection logic, the sizes and the security accounting; an end-to-end run with the fields added to M1 and M2 remains to be done.

\emph{Entropy estimate.} The physical-layer lengths come from the entropy model $H_{\mathcal{K}}$ of~\cite{arxivCompanion}, which is not a measured min-entropy. The post-quantum figures of Table~\ref{tab:pq} inherit this. A lower estimate moves sessions from the hybrid to the KEM-only case without loss of availability.

\emph{Eavesdropper correlation.} $\varepsilon_{\text{phy}}$ is small only if Eve's channel is decorrelated from the legitimate one. The entropy-bounded length does not account for a correlated eavesdropper~\cite{arxivCompanion, jana2009}, and the physical-layer path inherits this assumption. The KEM path does not.

\emph{Emulated channels.} All physical-layer contributions come from a cabled channel emulator; the laboratory over-the-air link supplied none. The hybrid makes this visible per session rather than hiding it.

\emph{Platform.} The costs were measured on x86-64. A deployment would use a constant-time implementation on the gNB and UE platforms, whose costs need separate measurement.

\section{Conclusion}
\label{sec:conclusion}

A post-quantum KEM and physical-layer SKG fail under different conditions, and their composition over the in-stack 5G~NR protocol costs no extra message or round trip. Treating the physical-layer key as an input of variable length, possibly zero, and returning hashes for the hybrid and the KEM-only key lets the gNB establish a session key on every session and know which ones rest on the channel. On 173 recorded in-stack outcomes this gave a key on all sessions and a physical-layer contribution on 90, none of them over the laboratory air link. At the stack's margin most emulator keys reach 128-bit post-quantum strength from the channel alone, but not at a statistical distance of $2^{-128}$, where ML-KEM supplies the security level and the channel an independent layer of known strength. ML-KEM-768 adds 2{,}336 bytes and about a quarter of a millisecond per session. The next steps are the in-stack hybrid run, measurements on the target platforms, and a channel placement that supplies physical-layer contributions over the air.

\end{document}